\documentclass[aps,prb,twocolumn]{revtex4-1}
\usepackage[a4paper,top=3.00cm,bottom=3.50cm,left=2.00cm,right=2.00cm]{geometry}
\usepackage{amsmath}
\usepackage{amssymb}
\usepackage{latexsym}
\usepackage{enumerate}
\usepackage{tgbonum}
\usepackage[utf8]{inputenc}
\fontfamily{cmr}\selectfont
\usepackage{graphicx}
\DeclareGraphicsExtensions{.eps, .pdf, .jpg, .png}
\graphicspath{{figs/}}
\usepackage[usenames,dvipsnames]{color}
\usepackage{xcolor}
\usepackage[colorlinks=true,urlcolor=blue,linkcolor=blue,citecolor=blue]{hyperref}
\newcommand{\be}{\begin{equation}}
\newcommand{\ee}{\end{equation}}
\newcommand{\ber}{\begin{eqnarray}}
\newcommand{\eer}{\end{eqnarray}}
\def\text#1{\mbox{\tiny #1}}
\def\omegarsq{\omega_{\text{rsq}}}
\def\rsq{\emph{rsq}}
\def\pha{\emph{pha}}
\def\vx{{\bf x}}
\def\vy{{\bf y}}
\def\vz{{\bf z}}
\def\vv{{\bf v}}
\def\vp{{\bf p}}
\def\vq{{\bf q}}
\def\vn{{\bf n}}
\def\vf{{\bf f}}
\def\vd{{\bf d}}
\def\vH{{\bf H}}
\def\cO{{\mathcal O}}
\newcommand{\He}{$^3$He}
\newcommand{\Heb}{$^3$He-B}
\def\ns{\negthickspace}
\def\nicefrac#1#2{\genfrac{}{}{}{1}{#1}{#2}}
\def\dangle#1{\frac{d\Omega_{#1}}{4\pi}}
\begin{document}
\title{
\vspace*{-20mm}\hspace*{-18mm}
{\tiny 
Published in: 
\emph{Proceedings of the 17th Inter. Conf. on Low Temp. Physics, LT-17, 
             Universit\"at Karlsruhe, 15-22 August 1984, pp.775-776,
             Elsevier Science Publishers B.V., 1984}
}
\vspace*{15mm}
\\
{Superfluid Flow Coupling of Zero Sound \& the Real Squashing Modes of \Heb}
} 
\author{J. A. Sauls}
\affiliation{
Joseph Henry Laboratories,
Jadwin Hall, 
Princeton University, Princeton, New Jersey}
%
\author{J. W. Serene}
\affiliation{
Applied Physics,
Becton Center,
Yale University, New Haven, Connecticut}
\date{August 15, 1984}
\begin{abstract}
Superfluid flow provides a coupling of zero sound to the real squashing (\rsq) modes in \Heb\ that is different from the particle-hole asymmetry (\pha) coupling predicted by Koch and W\"olfle.\cite{koc81} This superflow coupling is calculated in the BCS plus Fermi liquid theory and is shown to have a different angular dependent attenuation spectrum than the \pha\ coupling. The order of magnitude of this coupling is determined by superflow velocity, $\vv_s$, and known properties of \He, and should be observable at flow velocities well below the critical flow velocity.
\end{abstract}
\maketitle

Koch and W\"olfle found that the real squashing (\rsq) modes of \Heb\ couple weakly to zero sound because of particle-hole asymmetry (\pha), a small effect that cannot be related to parameters of the Fermi liquid theory.\cite{koc81} This coupling explained the initially unexpected appearance of one of the \rsq\ modes in sound attenuation spectra.\cite{gia80,mas80}

Here we show that superfluid flow also provides a coupling of zero sound and the \rsq\ modes. Because the superfluid velocity $\vv_s$, breaks particle-hole symmetry of the density matrix, the superflow coupling exists in the limit of exact particle-hole symmetry of the quasiparticle Hamiltonian. Consequently, this coupling does not depend on any of the poorly defined \pha\ parameters, and can be calculated exactly in the quasiclassical theory. The superflow coupling may be distinguished from the \pha\ coupling since the angular dependent attenuation spectrum is different for these two mechanisms; $\vv_s$ provides an additional direction in the fluid besides the magnetic field $\vH$, the wavevector $\vq$, and the rotation axis $\hat\vn$ that defines the B-phase order parameter.

The dispersion relation for sound with frequency $\omega$ and wavevector $\vq$ can be 
written as,\cite{koc81}
\be
\omega^2 = c_1^2 q^2\,\left\{1 + 2 \left(\frac{c_0-c_1}{c_1}\right)\,\xi(\omega)\right\}
\,,
\ee
where $c_0 (c_1)$ is the zero (first) sound velocity in normal \He. The coupling strengths of the \rsq\ modes are found from the $\ell=2$ response of the distribution function to a density wave, $[(c_0-c_1)/c_1]\,\xi(\omega) = \delta g_2/\delta g_0$, which we calculate using the quasiclassical kinetic theory.\cite{ser83} The nonequilibrium quasiclassical Green's function obeys a transport equation whose solutions give the quasiclassical distribution function $\delta g(\hat\vp;\vq,\omega)$ and the time-dependent order parameter, $\delta f(\hat\vp;\vq,\omega)$ in terms of molecular fields and the time-dependent gap $\vd(\hat\vp;\vq,\omega)$. The complete
solution requires information about the equilibrium order parameter, which for spatially varying states in \Heb\ may be parametrized by the superfluid velocity $\vv_s$ and the rotation axis $\hat\vn$ of the order parameter. For uniform superflow $\vv_s=v_s\,\hat\vv$ in a uniform texture 
with $\hat\vn$ parallel to the magnetic field $H\hat\vz$, the coupling of zero sound to the 
\rsq\ modes is given by
\be
\delta g_{\text{flow}}\ns=\ns c(\omega,T)\ns
\left(\frac{qv_f}{\Delta}\right)\ns
\left(\frac{p_f v_s}{\Delta}\right)\ns
\left(\hat\vq\cdot\hat\vp\right)\ns
\left(\hat\vv\cdot\hat\vp\right)\ns
\hat\vp\cdot\vd^{(+)},
\ee
where $d^{(+)}_i\equiv d_{i\alpha}(\hat\vp)_{\alpha}$ is the real part of the time-dependent 
gap and $c(\omega,T)$ is a known coefficient. Similarly, $\vd^{(+)}$ is driven by the
density, current and phase oscillations, with a coupling provided by $\vv_s$,
\ber
&&
\omega^2 d_{i\alpha} - \nicefrac{4}{5}\Delta^2\,
                       \left(d_{\beta\beta}\delta_{i\alpha}+d_{i\alpha}+d_{\alpha i}\right)
\nonumber
\\
&&
-4i\,g\omega\omega_{\text{L}}
\left(
\varepsilon_{i\beta\gamma}  d_{\gamma\beta}\hat\vz_{\alpha} + 
\varepsilon_{i\alpha\gamma} d_{\gamma\beta}\hat\vz_{\beta} + 
\varepsilon_{i\beta\gamma}  d_{\gamma\alpha}\hat\vz_{\beta}
\right) 
\nonumber
\\
&&
=
-\frac{6\Delta^2}{\lambda(\omega)}
\int\dangle{\hat\vp}\,\delta f_i(\hat\vp;\vq,\omega)\,(\hat\vp)_{\alpha}
\,,
\eer
where $\omega{\text{L}}=\gamma H/(1+Y F_0^a)$ is the effective Larmor frequency, $g$ is the
$J=2^+$ g-factor, $Y$ is the Yoshida function and $\lambda(\omega)$ is the Tsuneto function.
The driving field, $\delta\vf$, may be written in terms of the density response, $\delta g_0$,
\be
\delta\vf = c'(\omega,T)\ns 
\left(\frac{qv_f}{\Delta}\right)\ns
\left(\frac{p_f v_s}{\Delta}\right)\ns
\left(\hat\vq\cdot\hat\vp\right)\ns
\left(\hat\vv\cdot\hat\vp\right)\ns
(\hat\vp)\delta g_0 
\,.
\ee
The contribution of the \rsq\ modes to the zero sound dispersion relation becomes,\footnote{There is a contribution from the $J=0^+$ mode which we omit.}
\ber
&&
\hspace*{-6mm}
\xi_{\text{flow}}=A(\omega,T) c_1^2 q^2\left(\frac{p_f v_s}{\Delta}\right)^2\,
\sum_{\text{M}=-2}^{+2}\,p_{\text{M}}(\omega)\times
\\
&&
\hspace*{-7mm}
\left\{
3\left(\hat\vq\cdot\hat\vv\right)\ns
\left(\hat\vq_i t_{i\alpha}^{(\text{M})}\hat\vv_{\alpha}\right)\ns
\left(\hat\vq_j t_{j\beta}^{(\text{M})}\hat\vq_{\beta}\right)^*\ns
\ns+\ns
\nicefrac{2}{3}\left\vert\hat\vq_i t_{i\alpha}^{(\text{M})}\hat\vv_{\beta}\right\vert^2
\right\},
\nonumber
\eer
where $p_{\text{M}}(\omega)=\left(\omega^2-\nicefrac{8}{5}\Delta^2-2\omega\,\mbox{\footnotesize M}\,g\,\omega_{\text{L}}\right)^{-1}$. Coefficient $A(\omega,T)$ depends on Fermi liquid parameters $(F_0^s,F_1^s,F_2^s)$, is a smooth function of temperature, and of $\cO(1)$ for $\omega=\omegarsq$. The $J=2$ tensors, $t_{i\alpha}^{(\text{M})}$ are:
\ber
t_{i\alpha}^{(\text{0})}\,\,\,
&=&
\sqrt{\nicefrac{3}{2}}(\hat\vz_i\hat\vz_{\alpha}-\nicefrac{1}{3}\delta_{i\alpha})
\,,
\nonumber\\
t_{i\alpha}^{(\text{$\pm 1$})}
&=&
\mp\nicefrac{1}{2}
\left\{\hat\vz_i(\hat\vx\pm i\hat\vy)_{\alpha}+
\hat\vz_{\alpha}(\hat\vx\pm i\hat\vy)_i\right\}
\,,
\\
t_{i\alpha}^{(\text{$\pm 2$})}
&=&
\nicefrac{1}{2}(\hat\vx\pm i\hat\vy)_i(\hat\vx\pm i\hat\vy)_{\alpha}
\,.
\nonumber
\eer

The magnitude of the flow coupling is determined by $\left(\frac{p_f v_s}{\Delta}\right)^2$.
Compared with the \pha\ coupling calculated by Koch and W\"olfle, we find 
$\xi_{\text{flow}}=\xi_{\pha}$ for a flow velocity, $v_s^*$, given by
$(p_f v_s^*/\Delta)^2\simeq 8(\Delta/2E_f)^2\,\ln(0.1 E_f/\Delta)^2$, which gives
$v_s^*\sim 1$ mm/sec.

The \rsq\ modes may be observable at lower flow velocities because the angular dependence 
of the attenuation spectrum is different from that of the \pha\ coupling. 
For example, if $\vq\parallel\vH\parallel\hat\vn$ then the \pha\ couples only the $M=0$ 
mode,~\cite{koc81} while superflow gives additional attenuation peaks from $M=\pm 1$,
\ber
\xi_{\text{flow}}
&=&
\left(\nicefrac{22}{3}\right)\cos^2\beta\,p_0(\omega)
\nonumber\\
&+&
\nicefrac{1}{2}\sin^2\beta\{p_{+1}(\omega) + p_{-1}(\omega)\}
\,,
\eer
where $\cos\beta=\hat\vq\cdot\hat\vv$. In this case the $M=\pm 1$ modes directly reflect the superflow coupling. 

It is possible that the superflow coupling is responsible for the recently observed attenuation features attributed to the dispersion splitting of the \rsq\ modes.~\cite{shi82} Shivaram et al. associate the weak anomalies (B and C in Fig.~2 of Ref.~\onlinecite{shi82}) with the $|M|=1$ and $|M|=2$ modes. For $H=0$ superflow gives a coupling to all modes if $\hat\vn$ is not parallel to $\vq$, but a more detailed comparison with the experimental data is required to establish whether the B and C attenuation features of Ref.~\onlinecite{shi82} are the $|M|=1,2$ modes appearing as a result of thermally driven superflow.

The superflow coupling may be useful in studying nonequilibrium flow states generated by starting or stopping the rotation of \Heb. Since the flow coupling is known quantitatively, the flow field may be monitored directly using zero sound.

\acknowledgments
J.A.S. thanks the Low Temperature Laboratory of Helsinki University of Technology for their 
hospitality and services, and the Nordic Institute for Theoretical Atomic Physics for a 
visiting appointment during 1983-84.
%
%
\end{document}